\documentclass[conference]{IEEEtran}
\IEEEoverridecommandlockouts
\usepackage{cite}
\usepackage{amsmath,amssymb,amsfonts}
\usepackage{algorithmic}
\usepackage{graphicx}
\usepackage{textcomp}
\usepackage{xcolor}
\usepackage{booktabs}
\usepackage{url}
\usepackage{comment}
\usepackage{soul}

\def\BibTeX{{\rm B\kern-.05em{\sc i\kern-.025em b}\kern-.08em
    T\kern-.1667em\lower.7ex\hbox{E}\kern-.125emX}}
    
\begin{document}

\title{RAFT-Edit: Relative-Attribute Rectified Flow for Static Speaker Trait Editing \\
% in Speech Anonymization\\
\thanks{Supported by the Intelligence Advanced Research Projects Activity (IARPA) via Department of Interior/Interior Business Center (DOI/IBC) contract number 140D0424C0066. The U.S. Government is authorized to reproduce and distribute reprints for Governmental purposes notwithstanding any copyright annotation thereon. Disclaimer: The views and conclusions contained herein are those of the authors and should not be interpreted as necessarily representing the official policies or endorsements, either expressed or implied, of IARPA, DOI/IBC, or the U.S. Government.}
}

\author{
\IEEEauthorblockN{Waris Quamer, Mu-Ruei Tseng, Ghady Nasrallah and Ricardo Gutierrez-Osuna}
\IEEEauthorblockA{
\textit{Department of Computer Science and Engineering} \\
\textit{Texas A\&M University}\\
College Station, United States \\
\{quamer.waris, mtseng, ghadynasrallah, rgutier\}@tamu.edu \\
}
}

% \author{
% \IEEEauthorblockN{Anonymous Author(s)}
% \IEEEauthorblockA{
% % Paper under double-blind review
% \textit{dept. name of organization (of Aff.)} \\
% \textit{name of organization (of Aff.)}\\
% City, Country \\
% email address or ORCID
% }
% }

% \author{\IEEEauthorblockN{1\textsuperscript{st} Given Name Surname}
% \IEEEauthorblockA{\textit{dept. name of organization (of Aff.)} \\
% \textit{name of organization (of Aff.)}\\
% City, Country \\
% email address or ORCID}
% \and
% \IEEEauthorblockN{2\textsuperscript{nd} Given Name Surname}
% \IEEEauthorblockA{\textit{dept. name of organization (of Aff.)} \\
% \textit{name of organization (of Aff.)}\\
% City, Country \\
% email address or ORCID}
% \and
% \IEEEauthorblockN{3\textsuperscript{rd} Given Name Surname}
% \IEEEauthorblockA{\textit{dept. name of organization (of Aff.)} \\
% \textit{name of organization (of Aff.)}\\
% City, Country \\
% email address or ORCID}
% \and
% \IEEEauthorblockN{4\textsuperscript{th} Given Name Surname}
% \IEEEauthorblockA{\textit{dept. name of organization (of Aff.)} \\
% \textit{name of organization (of Aff.)}\\
% City, Country \\
% email address or ORCID}
% \and
% \IEEEauthorblockN{5\textsuperscript{th} Given Name Surname}
% \IEEEauthorblockA{\textit{dept. name of organization (of Aff.)} \\
% \textit{name of organization (of Aff.)}\\
% City, Country \\
% email address or ORCID}
% \and
% \IEEEauthorblockN{6\textsuperscript{th} Given Name Surname}
% \IEEEauthorblockA{\textit{dept. name of organization (of Aff.)} \\
% \textit{name of organization (of Aff.)}\\
% City, Country \\
% email address or ORCID}
% }

\maketitle

\begin{abstract} 
Speech reveals not only linguistic content and speaker identity, but also static traits such as age presentation, gender presentation, pitch, and voice quality, which can support profiling or unwanted inference. Although speaker anonymization aims to reduce such risks, most systems modify the speaker representation as a single identity variable, offering limited control over which traits are changed, preserved, or traded off against utility. To address this problem, we propose RAFT-Edit, a rectified-flow editor for controllable static-trait manipulation in normalized speaker-embedding space. Because paired recordings with controlled single-trait changes are unavailable, RAFT-Edit learns from real source-target transport pairs in embedding space using weakly supervised relative attribute rankers. By editing only the speaker embedding during resynthesis, RAFT-Edit provides a controllable tool for privacy-aware speech synthesis and studying how individual static-trait changes affect linkability and intelligibility in edited speech.
Experiments show that requested trait changes are reflected consistently in synthesized speech and that, under a fixed-ASV evaluation with original enrollment and edited trials, single-axis trait edits can increase original–edited EER while preserving ASR intelligibility.
\end{abstract}


\section{Introduction}
\label{sec:introduction}
Speech is a rich biometric signal. Beyond linguistic content, speech encodes a speaker's identity and a set of relatively stable paralinguistic traits, such as age, gender presentation, habitual pitch, accent, and voice quality, that persist across utterances and speaking conditions~\cite{nautsch2019preserving}. These \emph{static traits} are not merely correlates of identity: automatic systems can infer them directly from speaker embeddings or raw acoustics, making voice a vector for demographic profiling even when the downstream task does not require it~\cite{noe2021adversarial,rahman2026voice}. Protecting voice privacy therefore requires not only suppressing speaker identity, but understanding and selectively modifying the individual traits that underpin linkability and profiling risks.

Voice anonymization systems address this challenge by decomposing speech into content and speaker representations, and then modifying or replacing the speaker component before resynthesizing the utterance~\cite{nautsch2019preserving,tomashenko2022voiceprivacy}. The VoicePrivacy benchmarks have formalized this privacy-utility trade-off using speaker-verification equal error rate (EER), word error rate (WER), emotion preservation, and perceptual quality~\cite{tomashenko2024voiceprivacy}. Early systems replace the source x-vector embedding with a pseudo-speaker drawn from a distant pool~\cite{snyder2018xvectors,srivastava2020design,srivastava2022privacy}; later approaches generate artificial embeddings via distribution-preserving models or GANs~\cite{turner2020speaker,meyer2023anonymizing}. More recent work pushes anonymization toward real-time deployment, including streaming pipelines~\cite{quamer2024streaming,quamer2026tvtsyn,quamer2025darkstream}, and neural-codec-based systems~\cite{kuzmin2026stream} for streaming voice conversion and anonymization. These systems improve practical privacy protection, but their privacy mechanism is a \emph{global} speaker-replacement or speaker-generation operation. When linkability changes, it is therefore unclear which static traits drove the effect, which were preserved, and which changes degraded utility.

A recent attribute-based analysis found that inferred static traits remain a measurable privacy risk even after standard anonymization~\cite{rahman2026voice}. Prior work has explored attribute-driven privacy through adversarial disentanglement~\cite{noe2021adversarial, benaroya2021beyond}; however, these works 
focus on one or two attributes at a time and do not address the full set of static traits relevant to profiling risk. While they approach the problem from a privacy angle, controllable speech generation methods have shown that voice attributes are editable in latent space. For instance, VoiceLens used normalizing flows to factorize speaker embeddings into independent attribute dimensions and a residual identity component, enabling both the generation of new artificial voices and targeted attribute editing~\cite{shi2023voicelens}. Similarly, NANSY++ used three separate conditional normalizing flows for age, gender presentation, and pitch ~\cite{choi2022nansypp}, requiring one model per attribute. Other works addressed this through a GAN-based speaker VAE that disentangles identity from attributes~\cite{li2025controlling}, and text-prompt-based voice attribute editing~\cite{sheng2025voice}. 

These works confirm that static traits are malleable in speaker-embedding space, but leave open how to edit individual traits in a selective way, and how such controlled changes affect linkability and intelligibility. This is challenging because perceived traits such as age and gender presentation are subjective, fine-grained labels are scarce~\cite{noe2021adversarial}, and paired recordings with controlled single-trait changes are generally unavailable. Additionally, absolute target labels are poorly suited to speaker-trait editing, since the same nominal shift in age has different effects on a young speaker and an older one. We therefore express edits as \emph{relative displacements} from the source speaker's current position on each attribute axis, so that zero-valued controls preserve the corresponding trait and nonzero controls are interpreted in source context.

We address these challenges with RAFT-Edit, a relative-attribute-guided rectified-flow editor for static speaker traits in normalized speaker-embedding space. Inspired by RelGAN~\cite{wu2019relgan}, RAFT-Edit accepts requested score changes $\Delta s$ rather than absolute target labels. It uses weakly supervised rankers to define calibrated attribute axes and learns from real source-target speaker-embedding pairs, avoiding the need for paired trait-edited speech. At inference, RAFT-Edit modifies only the speaker embedding, conditioned on $\Delta s$ and the source speaker's current attribute position; the edited embedding is then rendered with a streaming model (TVTSyn~\cite{quamer2026tvtsyn}) while linguistic content is held fixed. 

We evaluate RAFT-Edit as a controllable analysis tool by validating the learned attribute axes, testing whether requested changes are reflected in synthesized speech, and modifying one trait control at a time while holding others fixed to measure effects on WER and original-edited EER. The main contributions of this work are:
\begin{itemize}
\item We introduce RAFT-Edit\footnote{Demo: \url{https://anonymousis23.github.io/demos/slt26-raft-edit/}}, a rectified-flow speaker embedding editor for privacy preserving speech synthesis with fine-grained control over age presentation, gender presentation, habitual pitch, and voice quality.
\item We train without paired trait-edited speech using weakly supervised relative attribute rankers and real source-target embedding pairs, achieving controlled edits with explicit preservation of inactive traits.
\item We evaluate how individual static-trait edits are reflected in synthesized speech and quantify their effect on original–edited ASV linkability and ASR intelligibility, presenting a per-trait analysis of the their trade-off.
\end{itemize}

\begin{figure*}[t]
    \centering
    \includegraphics[width=0.80\linewidth]{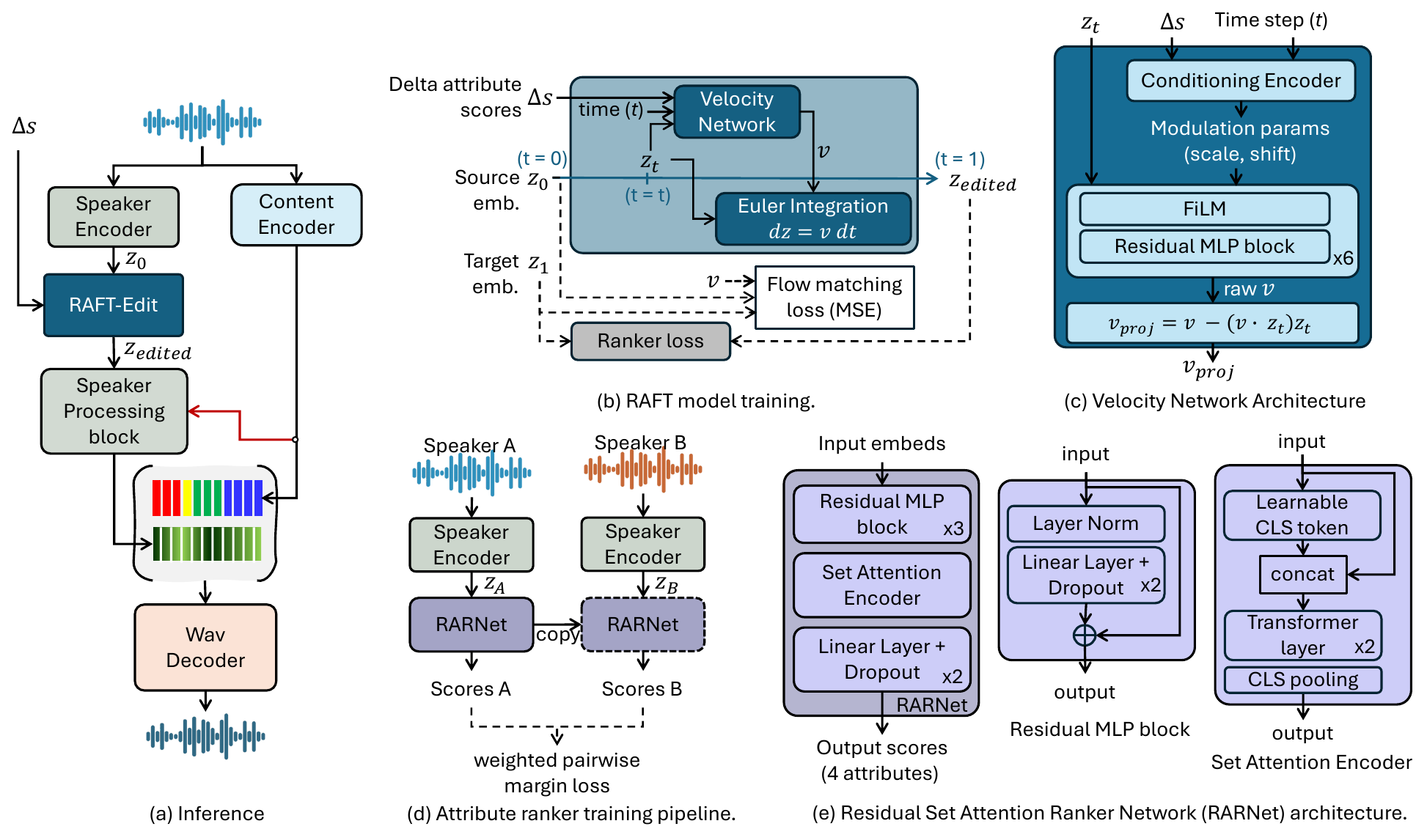}
    \vspace{-10pt}
    \caption{Overview of the proposed RAFT-Edit framework. (a) At inference, given source speaker embedding $z_0$, RAFT-Edit applies the relative control vector $\Delta s$ to produce $z_{\mathrm{edit}}$, which is rendered with the unchanged content. (b) During training, RAFT-Edit learns a rectified-flow velocity field between real source-target embeddings $(z_0,z_1)$ using flow-matching and frozen ranker-based attribute losses. (c) The velocity network uses FiLM-modulated residual blocks conditioned on $z_t$, $t$, and $\Delta s$, with tangent-space projection on the normalized embedding hypersphere. (d) The relative attribute ranker (RARNet) is trained with weighted pairwise ranking. (e) Architectural details for RARNet that maps embeddings to calibrated scores for speaker attributes.}
    \label{fig:model}
    \vspace{-15pt}
\end{figure*}

\vspace{-3pt}
\section{Methods}
\label{sec:method}

RAFT-Edit is a relative speaker-attribute editing framework that operates in a normalized speaker-embedding space. Given a source utterance, a content encoder extracts linguistic features, while a speaker encoder extracts a static speaker representation $z_0 \in \mathbb{R}^{704}$. RAFT-Edit takes $z_0$ and a user-specified relative control vector $\Delta s$, and produces an edited speaker embedding $z_{\mathrm{edit}} = F_\theta(z_0, \Delta s).$
The edited embedding, together with the original content representation, is then passed to a speech synthesizer to render the final waveform.

We consider four static speaker attributes: age presentation, gender presentation, habitual pitch, and voice quality as represented by harmonics-to-noise ratio (HNR). Controls are defined in a calibrated attribute-score space as,
\[s(z) = [s_{\mathrm{age}}(z), s_{\mathrm{gender}}(z), s_{\mathrm{pitch}}(z), s_{\mathrm{hnr}}(z)]\]
where $\Delta s$ specifies the desired relative movement from the source embedding's attribute position. For example, a positive age control asks the editor to make the voice sound relatively older than the source, while a zero-valued component indicates that the corresponding attribute should be preserved. 
% These controls are therefore interpreted as edits to perceived or acoustic correlates of static speaker traits, rather than as absolute demographic labels.

\subsection{Speaker embedding and speech synthesis}
\label{subsec:representation_rendering}

We represent each speaker by concatenating pre-trained ECAPA-TDNN \cite{desplanques2020ecapa} and x-vector \cite{snyder2018xvectors} embeddings (192 and 512 dims. respectively), yielding a 704-dim speaker representation. All embeddings are L2-normalized to lie on the unit hypersphere. For speaker-level modeling, utterance-level embeddings from the same speaker are averaged and re-normalized to form speaker centroids. RAFT-Edit operates only in this speaker-embedding space. To synthesize audio, we use TVTSyn \cite{quamer2026tvtsyn} as a fixed acoustic backend. Throughout our experiments, the source utterance's content representation is held fixed, while the original speaker embedding is replaced with the edited embedding $z_{\mathrm{edited}}$. This allows same linguistic content to be synthesized with modified speaker traits. 
% TVTSyn is not updated during RAFT-Edit training or evaluation.

% \vspace{-10pt}
\subsection{RAFT-Edit}
\label{subsec:relgan_raft}

RAFT-Edit adapts the relative-attribute formulation of RelGAN \cite{wu2019relgan} to the speaker-embedding domain and formulates static speaker trait editing as a task of speaker-embedding translation conditioned on relative attributes. So, rather than predicting an absolute target attribute state, the editor $F_\theta$ is conditioned on a relative control vector $\Delta s$, where nonzero components specify the attributes to edit and zero-valued components specify attributes to preserve. 
During training, the editor learns from source-target transport pairs $(z_0, z_1)$, where $z_1$ is a real speaker embedding sampled from the empirical speaker manifold. The relative condition is defined as
$\Delta s = s(z_1) - s(z_0),$
where $s(\cdot)$ denotes the calibrated attribute scores produced by the frozen ranker described in Section~\ref{subsec:ranker}. This makes the control source-relative: the same requested direction is interpreted with respect to the source embedding's current location on the learned attribute axes.

\textbf{Soft target construction.}
% We view this problem as speaker-embedding translation conditioned on relative attributes similar to the RelGAN \cite{wu2019relgan}. 
% Since no paired data exists in which the same speaker is recorded with controlled changes in age presentation, gender presentation, habitual pitch, or HNR, so we train RAFT-Edit using real speaker embeddings as soft targets. 
For each source embedding $z_0$, we select a target embedding $z_1$ from the same global split so that the ranker-score difference $s(z_1)-s(z_0)$ matches the requested edit as closely as possible. Since $z_1$ is always a real embedding, the target remains on the empirical speaker-embedding manifold.
Target selection balances three objectives: (1) the target should move in the requested direction on the active attributes; (2) attributes that are not being edited should remain close to their source values; and (3) the target should satisfy the identity constraint associated with the pair type. For ordinary editing pairs, we avoid large speaker movements; for speaker-distance-biased pairs, we intentionally expose the editor to targets farther from the source. We construct a mix of pair types, including single-trait pairs, multi-trait pairs, zero-delta pairs with $z_1=z_0$, random-manifold pairs, and speaker-distance-biased pairs. The final training condition $\Delta s$ is computed from the calibrated ranker-score difference b/w selected target and source embeddings.

We also condition the editor on the source speaker's coarse location on each attribute axis. For each attribute, the calibrated source score $s_a(z_0)\in[-1,1]$ is discretized using fixed ordinal bin edges, and the resulting bin index is embedded as an auxiliary conditioning signal. This lets the editor interpret the same requested displacement differently depending on the source region. For example, increasing age presentation from a low-age region is different from applying the same request near the high-age boundary.

\textbf{Rectified-flow editor.}
We formulate RAFT-Edit as a rectified-flow model on the unit hypersphere. For $t \sim \mathcal{U}(0,1)$, we define the normalized interpolation point
$z_t = \mathrm{norm}((1-t)z_0 + tz_1)$ where, $\mathrm{norm}(x) = x / \|x\|_2$.
The target velocity is the tangent projection of the source-target displacement:
\[v^\star(z_t) = \Pi_{z_t}(z_1 - z_0), \qquad \Pi_z(v) = v - \langle v,z\rangle z.\]
The velocity network predicts
\[v_\theta = v_\theta(z_t, t, \Delta s, m, s(z_0), b(z_0)),\]
where $b(z_0)$ denotes the ordinal-bin conditioning. Here, \(m\in\{0,1\}^4\) is the active-attribute mask, with \(m_a=1\) for attributes selected for editing and \(m_a=0\) otherwise. The network uses 128D sinusoidal time embedding, a 256D condition embedding for the edit controls and auxiliary variables, ordinal-bin embeddings for source-region conditioning, and six FiLM residual blocks operating on a 512D hidden state. The predicted velocity is projected onto the tangent space, and the edited embedding is obtained using Euler integration with \(K=2\) steps and step size \(h=1/K\) as:
$$z_{k+1} = \mathrm{norm}\left(z_k + h \cdot v_\theta(z_k,t_k,\Delta s,m,s(z_0),b(z_0))\right).$$

\textbf{Training objective.}
The editor is trained with a weighted composite objective that steers the edited embedding toward the target speaker through correct flow transport, aligns requested attribute changes, and suppresses unintended drift to inactive traits:
% \[\begin{aligned}
$\mathcal{L}_{\mathrm{main}} = \lambda_{\mathrm{rf}}\mathcal{L}_{\mathrm{rf}} + \lambda_{\mathrm{target}}\mathcal{L}_{\mathrm{target}} + \lambda_{\mathrm{attr}}\mathcal{L}_{\mathrm{attr}} + \lambda_{\mathrm{zero}}\mathcal{L}_{\mathrm{zero}} %\\
+ \lambda_{\mathrm{self}}\mathcal{L}_{\mathrm{self}} + \lambda_{\mathrm{cycle}}\mathcal{L}_{\mathrm{cycle}} + \lambda_{\mathrm{src}}\mathcal{L}_{\mathrm{src}} %\\
+ \lambda_{\mathrm{norm}}\mathcal{L}_{\mathrm{norm}} + \lambda_{\mathrm{radial}}\mathcal{L}_{\mathrm{radial}}$.
% \end{aligned}\]

The main transformation losses are flow matching, target matching, and attribute matching:
\[\mathcal{L}_{\mathrm{rf}} = \|v_\theta(z_t, t, \Delta s, m, s(z_0), b(z_0)) - v^\star(z_t)\|_2^2,\]
\[\mathcal{L}_{\mathrm{target}} = 1 - \cos(z_{\mathrm{edit}}, z_1), \qquad \mathcal{L}_{\mathrm{attr}} = \|s(z_{\mathrm{edit}}) - s(z_1)\|_2^2.\]
To reduce unintended drift, inactive attributes are explicitly preserved with
$\mathcal{L}_{\mathrm{zero}} = \|(1-m)\odot(s(z_{\mathrm{edit}})-s(z_0))\|_2^2.$
The remaining auxiliary terms enforce self-consistency for zero edits, cycle consistency under inverse controls, weak source retention for small requested movements, unit-norm embeddings after integration, and tangent-space stability by penalizing radial velocity components. We use  loss weights $(\lambda_{\mathrm{rf}}$, $\lambda_{\mathrm{target}}$, $\lambda_{\mathrm{attr}}$, $\lambda_{\mathrm{zero}}$, $\lambda_{\mathrm{self}}$, $\lambda_{\mathrm{cycle}}$, $\lambda_{\mathrm{src}}$, $\lambda_{\mathrm{norm}}$,  $\lambda_{\mathrm{radial}}$$)=(1.0, 0.75, 1.0, 0.5, 0.5, 0.25, 0.05, 0.1, 0.05)$.

%$\lambda_{\mathrm{rf}}=1.0$, $\lambda_{\mathrm{target}}=0.75$, %$\lambda_{\mathrm{attr}}=1.0$, $\lambda_{\mathrm{zero}}=0.5$, %$\lambda_{\mathrm{self}}=0.5$, $\lambda_{\mathrm{cycle}}=0.25$, %$\lambda_{\mathrm{src}}=0.05$, $\lambda_{\mathrm{norm}}=0.1$, and %$\lambda_{\mathrm{radial}}=0.05$. 

Finally, we use a sparse-control curriculum to expose the editor to partial edit requests. For a random subset of training examples, we sample a sparse mask \(m_{\mathrm{sp}}\) that keeps only one or two active attributes and define
$\Delta s_{\mathrm{sp}} = m_{\mathrm{sp}}\odot \Delta s.$
The model is then trained to perform  \(F_\theta(z_0,\Delta s_{\mathrm{sp}})\), matching the selected attribute changes while preserving inactive attributes. This turns the model from a full-vector transport mapper into a controllable attribute editor. The final loss is
$\mathcal{L}_{\mathrm{total}}
=
\mathcal{L}_{\mathrm{main}}
+
\mathcal{L}_{\mathrm{sparse}},
$
where $\mathcal{L}_{\mathrm{sparse}}$ reuses the attribute-matching, inactive-preservation, cycle-consistency, and source-retention terms under the sparse control $\Delta s_{\mathrm{sp}}$.

\subsection{Relative attribute ranker}
\label{subsec:ranker}

RAFT-Edit relies on continuous attribute scores $s(z)$ to define edit directions and evaluate whether an embedding has moved along the desired attribute axis. We therefore pre-train a frozen multi-attribute ranker $R_\phi$ (Figure~\ref{fig:model}d). The ranker maps speaker embeddings into a shared latent space using residual MLP adapters, processes them with a two-layer attention encoder, applies pooling, and predicts four scalar scores using independent attribute heads (Figure~\ref{fig:model}e). The ranker is trained using weak supervision: estimated pseudo-labels for age and gender presentation, and acoustic proxies for pitch and HNR.

For each attribute $a$, we construct high-confidence comparison pairs $(z_i,z_j)$ using an attribute-specific reliability margin $\tau_a$. A pair is retained only when
$|y_i^a-y_j^a| \geq \tau_a,$
where $y^a$ denotes the corresponding pseudo-label or acoustic proxy. Since 
these supervision signals are model-estimated and therefore noisy, the pairwise preference label and reliability weight are defined as
\[r_{ij}^a = \mathrm{sign}(y_i^a-y_j^a), \qquad w_{ij}^a = \min\left(\frac{|y_i^a-y_j^a|}{\tau_a}, w_{\max}\right).\]
This removes ambiguous comparisons and gives larger weight to pairs with more reliable relative ordering. The ranker is trained with a weighted pairwise margin loss,
\[\mathcal{L}_{\mathrm{rank}}^a = w_{ij}^a \max\left(0, \mu - r_{ij}^a(R_\phi^a(z_i)-R_\phi^a(z_j))\right),\]
where, $\mu$ is the ranking margin.
After training, raw ranker outputs are converted into calibrated scores. For each attribute, we compute the 5th and 95th percentile ranker scores, $(q_{05}^a$ and $q_{95}^a)$, on the training set and apply the affine calibration
\[s_a(z) = 2 \frac{R_\phi^a(z)-q_{05}^a}{q_{95}^a-q_{05}^a} - 1.\]
The resulting scores are clipped to $[-1,1]$ before being used as edit controls. During RAFT-Edit training, the ranker weights remain frozen, but gradients are backpropagated through the calibrated scores to update the velocity network.

\subsection{Experimental setup}
\label{subsec:experimental_setup}

The training pool is constructed from GLOBE \cite{wang2024globe}, NaturalVoices \cite{du2025naturalvoices}, LibriTTS \cite{zen2019libritts}, VoxCeleb1 \cite{nagrani2017voxceleb}, and VoxCeleb2 \cite{chung2018voxceleb2}. After preprocessing, the corpus contains 293k utterances from 31k speakers, split disjointly into 28k training speakers and 3k test speakers. We extract both utterance-level embeddings and speaker centroids, but build the RAFT-Edit transport bank primarily from speaker-level centroids to obtain stable supervision for static traits. Weak supervision is obtained from an off-the-shelf Wav2Vec2-based age/gender predictor~\cite{burkhardt2023speech} for normalized age estimates and male probabilities, and from Praat/Parselmouth for median log-F0 and median HNR over voiced frames. These signals serve only as noisy relative comparisons for ranker training, not as ground-truth attribute labels. The attribute ranker is trained for 10 epochs with batch size 256 using AdamW, a learning rate of $2\times10^{-4}$, weight decay $10^{-4}$, and a cosine schedule with 1,000 warmup steps. RAFT-Edit target construction yields 4.0M training transport pairs and 200k development pairs. The editor is trained for 10 epochs with batch size 512 using AdamW and a learning rate of $2\times10^{-4}$. Ranker-based supervision is enabled after 1,000 steps, and cycle consistency after 2,000 steps.

\begin{table}[t]
\centering
\caption{
Held-out pairwise validation of the frozen relative attribute rankers on speaker-disjoint evaluation data. 
% Pair accuracy measures whether the ranker correctly orders two embeddings along the target attribute. Weighted accuracy gives larger weight to high-confidence pairs with larger pseudo-label or acoustic-proxy differences. Spearman correlation is computed between the ranker-predicted pairwise score differences and the corresponding pseudo-label/acoustic-proxy differences. Age and gender-male are model-estimated pseudo-label axes; pitch and HNR are acoustic proxy axes.
}
\vspace{-5pt}
\label{tab:ranker_pairwise}
\resizebox{0.9\linewidth}{!}{
\begin{tabular}{l l r r r}
\toprule
\textbf{Attrib.} &
\textbf{Signal} &
\textbf{Pair Acc} $\uparrow$ &
\textbf{Wght Acc} $\uparrow$ &
\textbf{} $\rho$ $\uparrow$ \\
\midrule
Age &
Estim. age &
0.979 &
0.987 &
0.926 \\

Gender &
Prob(M) &
1.000 &
1.000 &
0.828 \\

Pitch &
Med. log-F0 &
0.992 &
0.992 &
0.957 \\

HNR &
Med. HNR &
0.979 &
0.985 &
0.908 \\
\bottomrule
\end{tabular}
}
\vspace{-10pt}
\end{table}

\begin{figure}[t]
    \centering
    \includegraphics[width=0.85\linewidth]{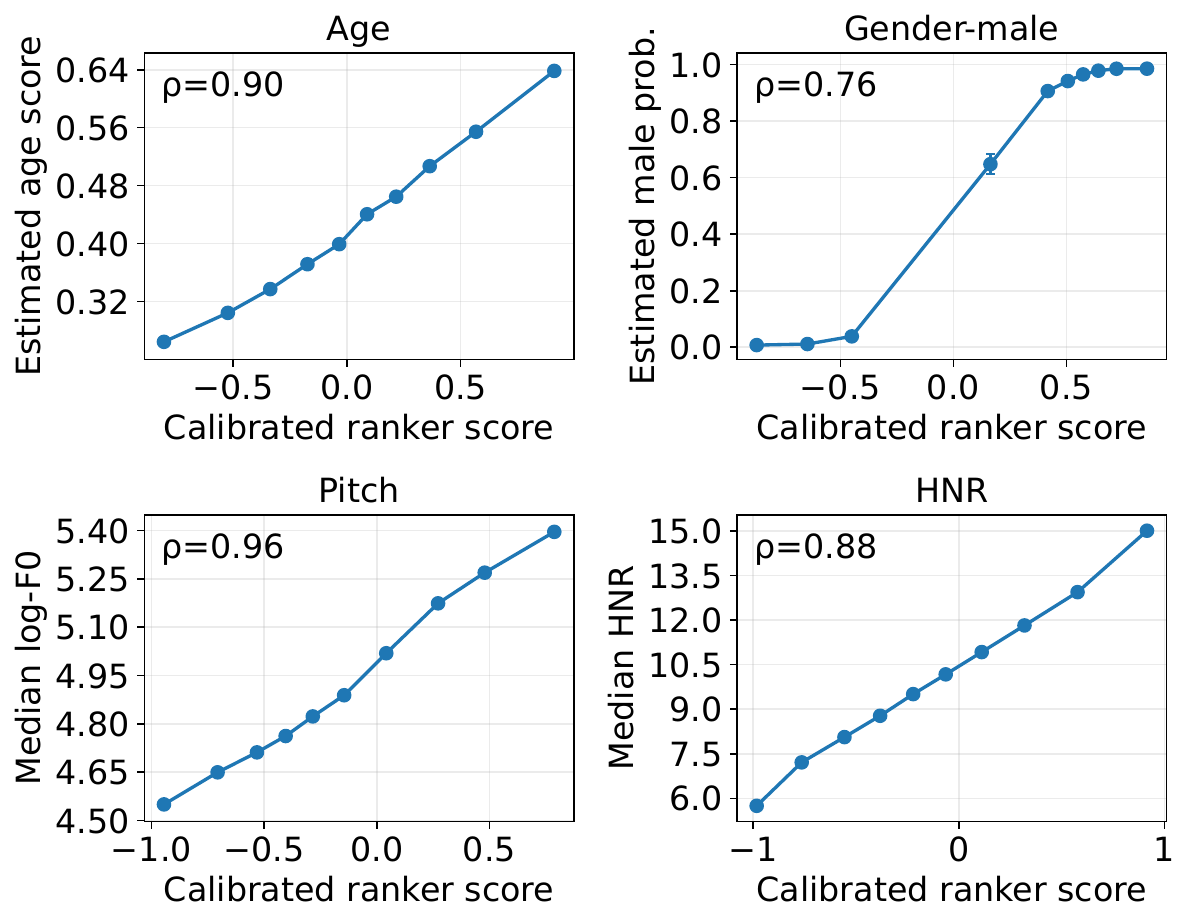}
    \vspace{-10pt}
    \caption{
    Calibration-axis validation of the frozen attribute ranker. Held-out test embeddings are sorted into ten quantile bins according to calibrated ranker score. Each point shows the mean calibrated ranker score and mean external proxy value within a bin. 
    Monotonic trends indicate that the calibrated ranker axes can track estimated age, model-estimated masculine gender presentation, median log-F0, and median HNR. 
    % \hl{increase font size in figures.--- \textbf{Done}}
    }
    \label{fig:calibration}
    \vspace{-15pt}
\end{figure}

\begin{figure*}[t]
    \centering
    \includegraphics[width=0.85\linewidth]{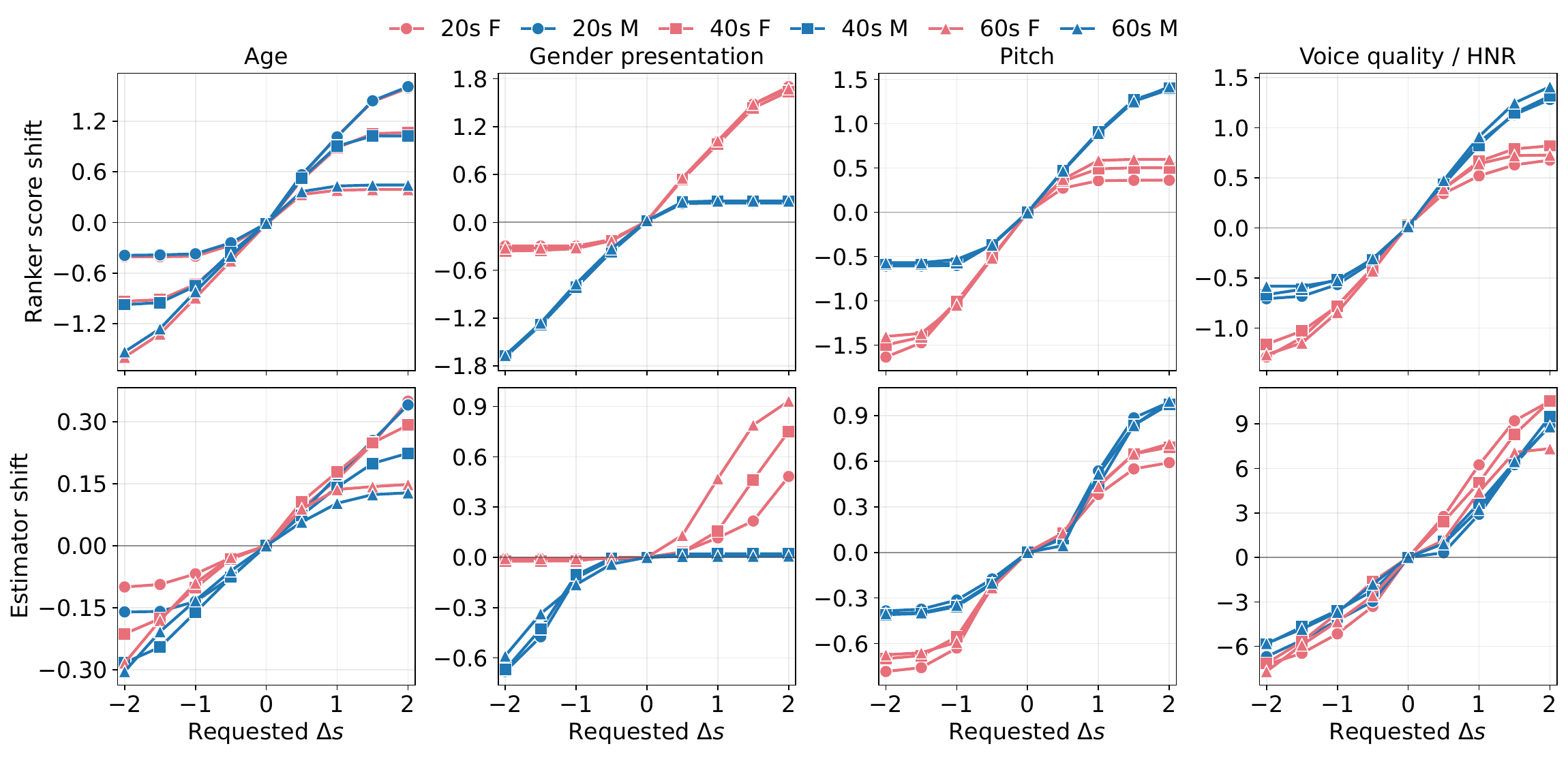}
    \vspace{-10pt}
    \caption{
    Attribute response to single-axis RAFT-Edit controls. The top row shows ranker-score shifts measured on edited speaker embeddings, while the bottom row shows shifts measured after TVTSyn rendering using external estimators: estimated age, estimated gender-male probability, median log-F0, and median HNR respectively. Curves are grouped by source age region (20s: $\circ$, 40s: $\square$, 60s: $\triangle$) and perceived gender-presentation group (\textbf{M}ale: blue, \textbf{F}emale: red). 
    RAFT-Edit produces mostly monotonic, source-dependent responses, with saturation near empirical attribute boundaries.
    % \hl{increase font size.  Use mnemonic colors and markers for age/gender:  male: blue; female: light red;  young: circle, middle-aged: square; senior: triangle.  Also, if you want to emphasize variability in the y-axis, it would help to make the plots taller rather than wider, or at least make them square. --- \textbf{Done}}
    }
    \label{fig:response_curve}
\end{figure*}

\begin{figure*}[t]
    \centering
    \vspace{-10pt}
    \includegraphics[trim={0 0 0 0},clip,width=0.85\linewidth]{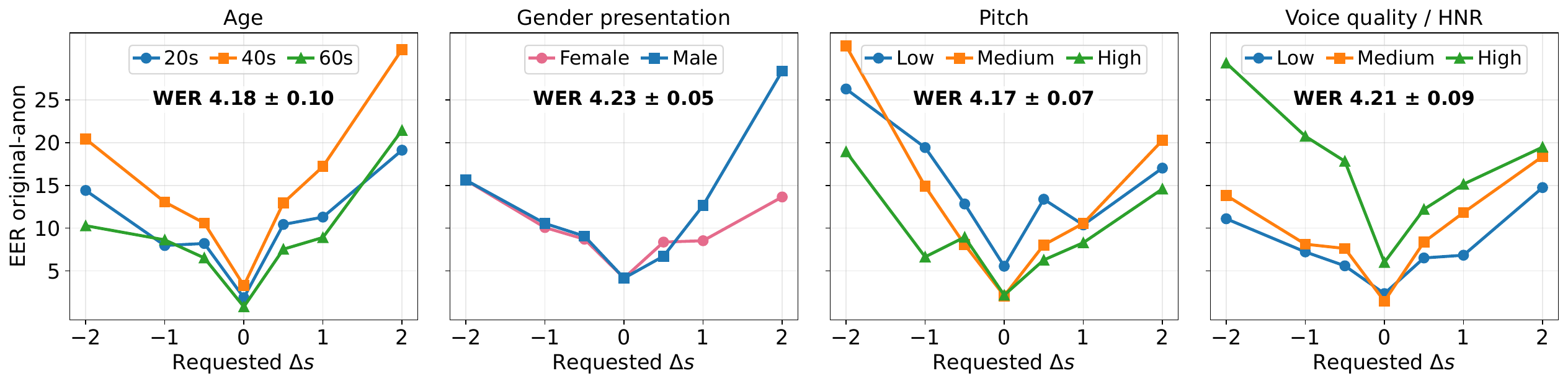}
    \vspace{-10pt}
    \caption{
    Original-anonymized EER as a function of the requested displacement $\Delta s$ for single-axis static-trait edits. Enrollment utterances remain original, while trial utterances are synthesized using the edited embeddings. Both enrollment and trial utterances are from the LibriTTS dev/test splits following VPC'24 evaluation plan~\cite{tomashenko2024voiceprivacy}. Moving away from $\Delta s=0$ generally increases unlinkability, with asymmetric behavior across edit direction and trait. Per-panel WER annotations show that ASR intelligibility remains stable across the sweeps, indicating that the privacy gains are not driven by degraded transcription quality. 
    % \hl{these figures look a bit empty and are averages across voices so the asymmetries are the result of biases in the corpus.  For each figure, it would be better to have several curves. Age: young, middle, old; Gender: M, F.  Pitch: low, medium, high; HNR: low, medium, high. This would be similar to what we did on your PCA editing paper. --- \textbf{Done.} But I don't see the same pattern what we saw in the PCA editing paper. }
    }
    \label{fig:eersweep}
    \vspace{-15pt}
\end{figure*}

\section{Results}
\label{sec:results}

\subsection{Validation of relative attribute rankers}
\label{subsec:ranker_validation}

We first evaluate whether the frozen rankers provide reliable relative attribute axes for RAFT-Edit. Since the editor uses ranker-defined scores for supervision and evaluation, the rankers need not be perfect absolute predictors; they must instead preserve the relative ordering of held-out speakers. We evaluate four axes: estimated age, estimated gender-male probability, median log-F0, and median HNR. For each held-out pair $(z_i,z_j)$, the label $\ell_{ij}^{a}\in\{-1,+1\}$ indicates which embedding has the larger value of attribute $a$. A prediction is correct when $\ell_{ij}^{a} \left(R_a(z_i)-R_a(z_j)\right) > 0.$

We report pair accuracy, weighted accuracy, and Spearman correlation. Pair accuracy measures correct relative ordering, weighted accuracy emphasizes high-confidence pairs with larger pseudo-label or acoustic-proxy gaps, and Spearman correlation measures monotonic agreement between ranker-score differences and supervision differences. As shown in Table~\ref{tab:ranker_pairwise}, all four rankers achieve at least (97.9\%) pairwise accuracy, with strong weighted accuracy and Spearman correlation. These results indicate that the learned ranker axes reliably capture the relative trends needed for RAFT-Edit supervision.

Figure~\ref{fig:calibration} confirms that the calibrated scores define meaningful editing axes. Estimated age, male probability, median log-F0, and median HNR all show monotonic increase with their corresponding calibrated ranker scores, with Spearman correlations of $0.90$, $0.76$, $0.96$, and $0.88$, respectively.
% These results support using the frozen rankers as relative control functions for RAFT-Edit, while maintaining the interpretation that age and gender-male are pseudo-label axes rather than ground-truth demographic labels.

\subsection{Attribute editing via RAFT-Edit}
\label{subsec:synth_attribute_response}
We next test whether RAFT-Edit produces the requested attribute changes and whether these changes remain measurable after speech synthesis. For each attribute, we vary one control value at a time over $\Delta s \in [-2,2]$, while setting the remaining attribute deltas to zero. We measure the response at two levels: (a) the ranker-score shift of the edited embedding, and (b) the corresponding waveform-level shift after TVTSyn rendering using external predictors or acoustic estimators.

Figure~\ref{fig:response_curve} shows consistent directional control in both embedding space and synthesized speech. Pitch and HNR exhibit the clearest waveform-level responses, with median log-F0 and median HNR changing smoothly with the requested control. Age and gender also move in the intended direction, but their responses are more source-dependent as younger speakers show more room for positive age edits, whereas older speakers respond more clearly to negative age edits. Similarly, pushing a source further toward an existing gender-presentation extreme tends to saturate, while moving it away from that extreme produces a larger response. These trends are expected for source-relative editing on a bounded empirical embedding manifold, where a fixed displacement value requests movement relative to the source's current position rather than the same absolute attribute change for every speaker.

\subsection{Linkability and intelligibility}
\label{subsec:privacy_evaluations}
We next perform single-axis trait editing, as shown in Figure~\ref{fig:eersweep} to test whether RAFT-Edit controls improve unlinkability without degrading ASR intelligibility. Moving away from the unedited condition ($\Delta s=0$) increases original-anonymized EER across all four traits, showing that controlled static-trait edits reduce speaker linkability. 
The effect is direction- and trait-dependent: positive age edits and negative pitch edits yield the largest EER gains, gender-presentation edits show strong effect when male-presenting sources are moved further toward the masculine direction, and HNR edits are comparatively balanced across directions except when high-HNR utterances are moved toward lower HNR.
% whereas HNR produces a more symmetric but smaller improvement.
At the same time, WER remains nearly unchanged across edits ($4.20\pm0.08$), close to the TVTSyn reconstruction baseline ($4.19\pm0.08$); the difference is not statistically significant under a paired \(t\)-test (\(p=0.115\)). 
To further assess speech quality, we compute UTMOS~\cite{saeki2022utmos}, which decreases from 3.61\(\pm\)0.78 for TVTSyn reconstruction to 3.50\(\pm\)0.78 after RAFT-Edit (\(\Delta=0.11\), paired \(t\)-test \(p<0.01\)). Thus, trait editing introduces a statistically significant but small reduction in predicted naturalness, while ASR intelligibility remains unchanged.
These results suggest that different trait-editing directions provide different linkability reductions while largely preserving ASR utility, with a small objective quality cost.

\begin{table}[t]
\centering
\setlength\tabcolsep{1pt}
\caption{
Controllability evaluation for single-axis attribute edits for baselines and ablations.
}
\vspace{-5pt}
\label{tab:raft_edit_ablation_controllability}
\resizebox{0.80\linewidth}{!}{
\begin{tabular}{lccc}
\toprule
\textbf{Model} & \textbf{Dir. Acc.} $\uparrow$ & \textbf{Monotonicity} $\uparrow$ & \textbf{Leakage} $\downarrow$ \\
\midrule
\textbf{Baselines} & & & \\
Linear Attr. Dir. & \textbf{100.0} & 0.987 & 0.269 \\
Residual MLP Ed. & 73.4 & 0.321 & 0.152 \\
\midrule
\textbf{RAFT-Edit} & \underline{99.5} & \textbf{0.993} & \textbf{0.086} \\
w/o bin cond. & 96.4 & 0.940 & 0.140 \\
w/o sparse preserv. & 99.5 & 0.965 & 0.185 \\
\bottomrule
\end{tabular}
}
\vspace{-15pt}
\end{table}

\subsection{Baselines and RAFT-Edit Ablations}
\label{subsec:raft_edit_ablations}

We compare RAFT-Edit against two baselines. The \textit{Linear Attribute Direction} baseline estimates one global direction per attribute and edits embeddings by moving along a scaled combination of these directions. The \textit{Residual MLP Editor} predicts the edited embedding directly from the source embedding and requested displacement, using the same input/output space, conditioning variables, and training setup as RAFT-Edit, but without rectified-flow transport. We report three controllability metrics: directional accuracy (whether the edited attribute moves in the requested direction), monotonicity (Spearman correlation between requested $\Delta s$ and measured attribute shift), and leakage (drift in scores along inactive attributes in the attribute-ranker space).

As shown in Table~\ref{tab:raft_edit_ablation_controllability}, the Linear Attribute Direction achieves perfect directional accuracy and high monotonicity (0.987), since its directions are estimated directly from high-low ranker-score groups. However, this comes with large inactive-attribute drift, with leakage of $0.269$ compared with $0.086$ for RAFT-Edit; its limitation is not lack of movement but poor disentanglement.
The Residual MLP Editor performs worse across all three metrics, suggesting that direct endpoint regression is less stable than flow-based transport for control-conditioned editing. RAFT-Edit matches the directional accuracy of the linear baseline (99.5\%) while achieving the highest monotonicity (0.993) and reducing leakage by $3\times$ to 0.086, indicating more disentangled attribute manipulation.

We further ablate two components of RAFT-Edit: ordinal bin conditioning, which provides coarse source-region information along each attribute axis, and sparse preservation, which explicitly trains the editor to move only active attributes. Removing bin conditioning reduces directional accuracy and monotonicity while increasing leakage, showing that source-region information helps interpret relative controls. Removing sparse preservation keeps directional accuracy high but doubles the leakage from $0.086$ to $0.185$, indicating that sparse-control training is important for preserving inactive traits. 
% Overall, the full model gives the best trade-off between reliable control response and disentangled editing.

\begin{table}[t]
\centering
\setlength\tabcolsep{1pt}
\caption{
Subjective directional accuracy of RAFT-Edit attribute modifications. Directional accuracy is the percentage of responses consistent with the edited direction.
}
\vspace{-5pt}
\label{tab:subjective_directionality}
\resizebox{0.80\linewidth}{!}{
\begin{tabular}{llcccccc}
\toprule
\textbf{Attribute} &
\textbf{Edit direction} &
\textbf{Dir. Acc.} $\uparrow$ &
\textbf{95\% CI} 
% &
% \textbf{Conf. Correct} &
% \textbf{Conf. Incorrect} 
\\
\midrule
Age &
Younger / Older &
89.7 &
[86.0, 92.5] 
% &
% 5.09 &
% 4.09 
\\

Gender  &
Less / More masculine &
93.5 &
[90.4, 95.7] 
% &
% 5.66 &
% 5.27 
\\

Pitch &
Lower / Higher pitch &
90.3 &
[86.6, 93.1]
% &
% 6.07 &
% 5.68 
\\

HNR &
Noisier / Cleaner &
96.1 &
[93.6, 97.6] 
% &
% 6.06 &
% 4.93 
\\

\midrule
\textbf{Average} &
-- &
\textbf{92.4} &
-- 
% &
% \textbf{5.72} &
% \textbf{4.99} 
\\
\bottomrule
\end{tabular}
}
\vspace{-15pt}
\end{table}

\subsection{Subjective Evaluation}
\label{subsec:subjective_evaluations}

Finally, we run a subjective listening test to check whether RAFT-Edit edits are perceived in the intended direction. For each attribute, listeners (N=20) hear an unedited synthesized reference and an edited sample generated with either a positive or negative displacement. They then choose which sample sounds older, more masculine-presenting, higher-pitched, or cleaner/more periodic, depending on the target attribute. We report directional accuracy, defined as the percentage of responses that agree with the requested edit direction.

As shown in Table~\ref{tab:subjective_directionality}, listeners identify the intended direction well above chance for all four controls. Voice quality/HNR achieves the highest accuracy at 96.1\%, followed by gender presentation at 93.5\%, pitch at 90.3\%, and age at 89.7\%. Age is the most difficult attribute, likely because perceived age depends on multiple acoustic cues rather than a single isolated signal. Overall, the average directional accuracy is 92.4\%, indicating that RAFT-Edit produces perceptually meaningful static-trait changes.

\section{Discussion}
\label{sec:discussion}

RAFT-Edit provides a controllable alternative to treating speaker embeddings as monolithic identity variables. The ranker validation and synthesized-speech response curves show that the learned axes are meaningful in both embedding space and rendered speech. The linkability--intelligibility analysis further shows that RAFT-Edit can serve as both a diagnostic tool for trait-level privacy analysis and a controllable component for privacy-aware speech synthesis. Several limitations remain. Age and gender-presentation controls rely on pseudo-labels, and HNR is only a proxy for voice quality, so these axes should be interpreted as perceived or acoustic correlates rather than absolute demographic labels. Our single-axis analysis isolates trait effects but does not define a full anonymization policy. Future work can incorporate privacy-aware objectives, such as ASV-distance losses from synthesized speech, and learn multi-attribute editing policies that optimize privacy, utility, and realism jointly.

\section*{Acknowledgment}
% Supported by the Intelligence Advanced Research Projects Activity (IARPA) via Department of Interior/Interior Business Center (DOI/IBC) contract number 140D0424C0066. The U.S. Government is authorized to reproduce and distribute reprints for Governmental purposes notwithstanding any copyright annotation thereon. Disclaimer: The views and conclusions contained herein are those of the authors and should not be interpreted as necessarily representing the official policies or endorsements, either expressed or implied, of IARPA, DOI/IBC, or the U.S. Government.

LLMs were used to improve writing clarity, grammar, and style. No experimental design, data analysis, or result interpretation relied on automated tools. 

\bibliographystyle{IEEEtran}
\bibliography{mybib}

@article{nautsch2019preserving,
  title={Preserving privacy in speaker and speech characterisation},
  author={Nautsch, Andreas and Jim{\'e}nez, Abelino and Treiber, Amos and Kolberg, Jascha and Jasserand, Catherine and Kindt, Els and Delgado, H{\'e}ctor and Todisco, Massimiliano and Hmani, Mohamed Amine and Mtibaa, Aymen and others},
  journal={Computer Speech \& Language},
  volume={58},
  pages={441--480},
  year={2019},
  publisher={Elsevier}
}

@article{rahman2026voice,
  title={Voice Privacy from an Attribute-based Perspective},
  author={Rahman, Mehtab Ur and Larson, Martha and Tejedor-Garcia, Cristian},
  journal={arXiv preprint arXiv:2603.20301},
  year={2026}
}

@article{tomashenko2022voiceprivacy,
  title={The voiceprivacy 2020 challenge: Results and findings},
  author={Tomashenko, Natalia and Wang, Xin and Vincent, Emmanuel and Patino, Jose and Srivastava, Brij Mohan Lal and No{\'e}, Paul-Gauthier and Nautsch, Andreas and Evans, Nicholas and Yamagishi, Junichi and O’Brien, Benjamin and others},
  journal={Computer Speech \& Language},
  volume={74},
  pages={101362},
  year={2022},
  publisher={Elsevier}
}

@article{tomashenko2024voiceprivacy,
  title={The voiceprivacy 2024 challenge evaluation plan},
  author={Tomashenko, Natalia and Miao, Xiaoxiao and Champion, Pierre and Meyer, Sarina and Wang, Xin and Vincent, Emmanuel and Panariello, Michele and Evans, Nicholas and Yamagishi, Junichi and Todisco, Massimiliano},
  journal={arXiv preprint arXiv:2404.02677},
  year={2024}
}

@inproceedings{snyder2018xvectors,
  title={X-vectors: Robust dnn embeddings for speaker recognition},
  author={Snyder, David and Garcia-Romero, Daniel and Sell, Gregory and Povey, Daniel and Khudanpur, Sanjeev},
  booktitle={Proc. ICASSP},
  pages={5329--5333},
  year={2018},
}

@inproceedings{srivastava2020design,
  author={Brij Mohan Lal Srivastava and N. Tomashenko and Xin Wang and Emmanuel Vincent and Junichi Yamagishi and Mohamed Maouche and Aurélien Bellet and Marc Tommasi},
  title={{Design Choices for X-Vector Based Speaker Anonymization}},
  year=2020,
  booktitle={Proc. Interspeech},
  pages={1713--1717},
}

@article{srivastava2022privacy,
  title={Privacy and utility of x-vector based speaker anonymization},
  author={Srivastava, Brij Mohan Lal and Maouche, Mohamed and Sahidullah, Md and Vincent, Emmanuel and Bellet, Aur{\'e}lien and Tommasi, Marc and Tomashenko, Natalia and Wang, Xin and Yamagishi, Junichi},
  journal={IEEE/ACM Transactions on Audio, Speech, and Language Processing},
  volume={30},
  pages={2383--2395},
  year={2022},
  publisher={IEEE}
}

@article{turner2020speaker,
  title={Speaker anonymization with distribution-preserving x-vector generation for the voiceprivacy challenge 2020},
  author={Turner, Henry and Lovisotto, Giulio and Martinovic, Ivan},
  journal={arXiv preprint arXiv:2010.13457},
  year={2020}
}

@inproceedings{meyer2023anonymizing,
  title={Anonymizing Speech with Generative Adversarial Networks to Preserve Speaker Privacy},
  author={Meyer, Sarina and Tilli, Pascal and Denisov, Pavel and Lux, Florian and Koch, Julia and Vu, Ngoc Thang},
  booktitle={2022 IEEE SLT Workshop},
  pages={912--919},
  year={2023},
}

@inproceedings{
quamer2026tvtsyn,
title={{TVTS}yn: Content-Synchronous Time-Varying Timbre for Streaming Voice Conversion and Anonymization},
author={Waris Quamer and Mu-Ruei Tseng and Ghady Nasrallah and Ricardo Gutierrez-Osuna},
booktitle={The Fourteenth International Conference on Learning Representations},
year={2026},
}

@inproceedings{quamer2024streaming,
  title={End-to-end streaming model for low-latency speech anonymization},
  author={Quamer, Waris and Gutierrez-Osuna, Ricardo},
  booktitle={2024 IEEE Spoken Language Technology Workshop (SLT)},
  pages={727--734},
  year={2024},
  organization={IEEE}
}

@INPROCEEDINGS{quamer2025darkstream,
  author={Quamer, Waris and Gutierrez-Osuna, Ricardo},
  booktitle={2025 IEEE Automatic Speech Recognition and Understanding Workshop (ASRU)}, 
  title={DarkStream: real-time speech anonymization with low latency}, 
  year={2025},
  volume={},
  number={},
  pages={1-7},
  doi={10.1109/ASRU65441.2025.11434609}
}

@article{kuzmin2026stream,
  title={Stream-Voice-Anon: Enhancing Utility of Real-Time Speaker Anonymization via Neural Audio Codec and Language Models},
  author={Kuzmin, Nikita and Liu, Songting and Lee, Kong Aik and Chng, Eng Siong},
  journal={arXiv preprint arXiv:2601.13948},
  year={2026}
}

@inproceedings{noe2021adversarial,
  title={Adversarial Disentanglement of Speaker Representation for Attribute-Driven Privacy Preservation},
  author={No{\'e}, Paul-Gauthier and Mohammadamini, Mohammad and Matrouf, Driss and Parcollet, Titouan and Nautsch, Andreas and Bonastre, Jean-Fran{\c{c}}ois},
  booktitle={Proc. Interspeech 2021},
  pages={1902--1906},
  year={2021}
}

@article{benaroya2021beyond,
  title={Beyond Voice Identity conversion: manipulating voice attributes by adversarial learning of structured disentangled representations},
  author={Benaroya, Laurent and Obin, Nicolas and Roebel, Axel},
  journal={arXiv preprint arXiv:2107.12346},
  year={2021}
}

@article{shi2023voicelens,
  title={VoiceLens: controllable speaker generation and editing with flow},
  author={Shi, Yao and Li, Ming},
  journal={arXiv preprint arXiv:2309.14094},
  year={2023}
}

@article{choi2022nansypp,
  title={NANSY++: Unified voice synthesis with neural analysis and synthesis},
  author={Choi, Hyeong-Seok and Yang, Jinhyeok and Lee, Juheon and Kim, Hyeongju},
  journal={arXiv preprint arXiv:2211.09407},
  year={2022}
}

@article{li2025controlling,
  title={Controlling your Attributes in Voice},
  author={Li, Xuyuan and Wang, Zengqiang Shang and Zhang, Pengyuan and others},
  journal={arXiv preprint arXiv:2501.01674},
  year={2025}
}

@article{sheng2025voice,
  title={Voice attribute editing with text prompt},
  author={Sheng, Zheng-Yan and Liu, Li-Juan and Ai, Yang and Pan, Jia and Ling, Zhen-Hua},
  journal={IEEE Transactions on Audio, Speech and Language Processing},
  year={2025},
  publisher={IEEE}
}

@inproceedings{wu2019relgan,
  title={Relgan: Multi-domain image-to-image translation via relative attributes},
  author={Wu, Po-Wei and Lin, Yu-Jing and Chang, Che-Han and Chang, Edward Y and Liao, Shih-Wei},
  booktitle={Proceedings of the IEEE/CVF international conference on computer vision},
  pages={5914--5922},
  year={2019}
}

@inproceedings{desplanques2020ecapa,
  title={ECAPA-TDNN: Emphasized Channel Attention, Propagation and Aggregation in TDNN based speaker verification},
  author={Desplanques, Brecht and Thienpondt, Jenthe and Demuynck, Kris},
  booktitle={Proc. INTERSPEECH},
  pages={3830--3834},
  year={2020},
}

@inproceedings{wang2024globe,
  title={GLOBE: A High-quality English Corpus with Global Accents for Zero-shot Speaker Adaptive Text-to-Speech},
  author={Wang, Wenbin and Song, Yang and Jha, Sanjay},
  booktitle={Proc. Interspeech 2024},
  pages={1365--1369},
  year={2024}
}

@article{du2025naturalvoices,
  title={NaturalVoices: A Large-Scale, Spontaneous and Emotional Podcast Dataset for Voice Conversion},
  author={Du, Zongyang and Chandra, Shreeram Suresh and Ulgen, Ismail Rasim and Mahapatra, Aurosweta and Salman, Ali N and Busso, Carlos and Sisman, Berrak},
  journal={arXiv preprint arXiv:2511.00256},
  year={2025}
}

@inproceedings{zen2019libritts,
  title     = {{LibriTTS: A Corpus Derived from LibriSpeech for Text-to-Speech}},
  author    = {Heiga Zen and Viet Dang and Rob Clark and Yu Zhang and Ron J. Weiss and Ye Jia and Zhifeng Chen and Yonghui Wu},
  year      = {2019},
  booktitle = {{Interspeech 2019}},
  pages     = {1526--1530},
  doi       = {10.21437/Interspeech.2019-2441},
  issn      = {2958-1796},
}

@inproceedings{nagrani2017voxceleb,
  title     = {{VoxCeleb: A Large-Scale Speaker Identification Dataset}},
  author    = {Arsha Nagrani and Joon Son Chung and Andrew Zisserman},
  year      = {2017},
  booktitle = {{Interspeech 2017}},
  pages     = {2616--2620},
  doi       = {10.21437/Interspeech.2017-950},
  issn      = {2958-1796},
}

@inproceedings{chung2018voxceleb2,
  title={Voxceleb2: Deep speaker recognition},
  author={Chung, Joon Son and Nagrani, Arsha and Zisserman, Andrew},
  booktitle={Proceedings of the Annual Conference of the International Speech Communication Association, INTERSPEECH},
  volume={2018},
  pages={1086--1090},
  year={2018}
}

@inproceedings{burkhardt2023speech,
  title={Speech-based age and gender prediction with transformers},
  author={Burkhardt, Felix and Wagner, Johannes and Wierstorf, Hagen and Eyben, Florian and Schuller, Bj{\"o}rn},
  booktitle={Speech Communication; 15th ITG Conference},
  pages={46--50},
  year={2023},
  organization={VDE}
}

@inproceedings{saeki2022utmos,
  title={UTMOS: UTokyo-SaruLab System for VoiceMOS Challenge 2022},
  author={Saeki, Takaaki and Xin, Detai and Nakata, Wataru and Koriyama, Tomoki and Takamichi, Shinnosuke and Saruwatari, Hiroshi},
  booktitle={Proc. Interspeech 2022},
  pages={4521--4525},
  year={2022}
}

\end{document}